# Direct tracking finds no light-induced slowing of carbon nanotube diffusion in water

Yining Gan, Qi Pan, Steve Granick

Department of Polymer Science and Engineering

University of Massachusetts, Amherst, MA 01003

## Abstract

Light has been reported to slow the diffusion of single-walled carbon nanotubes in water by up to 50%, an effect attributed to quantum friction between excitons and water. The main evidence came from fluorescence correlation spectroscopy. Here we track nanotubes of the same product directly, both shorter nanotubes (~1 μm long, whose orientations are blurred at our frame rate) and longer nanotubes (~2 μm long, whose orientations are resolvable). For the shorter nanotubes, after removing the bias from intensity-dependent detection, the diffusion coefficient changes over a twentyfold range of intensity are zero within the statistical uncertainty, $0.2 \pm 0.5\%$ per kW $cm^{-2}$ (estimate ± SE). This is inconsistent with the decrease of at least 1.6% per kW $cm^{-2}$ implied by the reported dependence. For the longer nanotubes, tracked over a two-fold range of intensity, we find no significant change in translational or rotational diffusion when the intensity is increased or decreased.

## Introduction

Kistwal et al. reported that the translational diffusion coefficient D of single-walled carbon nanotubes (SWCNTs) in water decreases linearly with illumination power over a ninefold range [1]. They attributed the slowing to exchange of momentum between water and delocalized excitons in the nanotubes, a form of the quantum friction predicted for water on graphitic carbon [2]. The slowing disappeared when $sp^3$ quantum defects localized the excitons.

If real and general, the effect would bias many measurements now considered routine. Diffusion coefficients measured by fluorescence are converted into hydrodynamic sizes and local viscosities using the Stokes-Einstein relation. Illumination-dependent friction would distort these conversions for any photoexcited particle. SWCNTs are also tracked in tissue to map the extracellular space [3] on the assumption that their mobility does not depend on the light used to image them.

Most of the evidence in ref. 1 comes from fluorescence correlation spectroscopy (FCS), which infers motion from fluctuations in fluorescence intensity. Photophysical processes such as blinking, photobleaching, and optical saturation also produce such fluctuations, changing the decay times that FCS measures [4-6]. Single-particle tracking circumvents this because it measures displacement directly and needs no model of emission kinetics. Ref. 1 also tracked nanotubes, but only at intensities up to about 0.15 kW $cm^{-2}$.

Using the same nanotube product as ref. 1, we track large ensembles of shorter SWCNTs over a twenty-fold range of intensity. We also follow individual longer nanotubes. This removes change of the detected population with intensity and allows us to resolve their rotational motion as well as translational diffusion parallel and perpendicular to the nanotube axis.

## Results

Analyzing trajectories of at least 25 frames at each intensity, the 600 brightest trajectories in each instance (Fig. 1a,b), the translational diffusion coefficient D of each trajectory is taken from the slope between the first two points of its mean-squared displacement (MSD). This slope is free of static localization error and motion blur, whose influence on MSD is a constant offset [7]. Fitting only the first two points is optimal when the reduced localization error $\sigma^2/D\Delta t$ is small [8], which applies here (0.06). The ensemble-average MSDs are linear over 10 time lags and show no ordering with intensity (Fig. 1c). The mean D was the same at the lowest and highest intensities, 2.45 $\mu m^2$ $s^{-1}$. When intermediate intensities are included in this comparison, D increases by +(1.3 ± 0.6)% per kW $cm^{-2}$when one analyzes all nanotubes regardless of their intensity, but when one restricts the analysis to the 600 brightest at each intensity, the change of + (0.2 ± 0.5)% (estimate ± SE) is zero within the statistical uncertainty.

Shorter nanotubes emit fewer photons and diffuse faster, so more of them are above the detection threshold, the higher the intensity. For this reason, we attribute to detection that the number of analyzed trajectories rose from 621 at the smallest intensity to 834 at the largest (Fig. 1b) and that the mean D of the three higher-intensity groups is higher than that of the four lower-intensity groups. It is natural to question the possible influence of laser heating, but inspection shows that it contributes 0.3% per kW $cm^{-2}$ (Methods).

Avoiding changes in detected population, we also follow 13 longer nanotubes individually. Each was recorded twice at each of 1.3, 2.5 and 3.8 kW $cm^{-2}$, giving 78 recordings each of them 1,000 frames long. We resolve displacements into components parallel and perpendicular to the tube axis (Fig. 2a); the inset shows how the tube axis is identified. We also resolve in-plane rotation, tracked as the mean-square angular displacement, MSAD (Fig. 2b); rotation is an independent check because it does not require locating the center of mass. The MSDs and MSADs overlap regardless of intensity (Fig. 2a,b). Averaged over all intensities, the means are $D_{//}$ = 1.63 $\mu m^2$ $s^{-1}$, $D_{\perp}$ = 0.76 $\mu m^2$ $s^{-1}$ and $D_r$ = 1.93 $rad^2$ $s^{-1}$ ($D_t$ = 1.20 $\mu m^2$ $s^{-1}$). A small tendency for 7 of the nanotubes to display more rapid $D_r$ with increasing intensity is not confirmed for the other 6 nanotubes, and is tentatively ascribed to random fluctuation. The translational diffusion has no statistically significant dependence on laser intensity. For this, the increment is 1% between the lowest and highest intensities.

The anisotropy, $D_{//}/D_{\perp} \approx 2.1$, exceeds the predicted bulk value of a slender rod, which is <2 at every aspect ratio [9]. Hydrodynamic theory for a long cylinder between parallel walls predicts a higher transverse-to-axial drag ratio [10], so wall confinement could account for much of the excess.

As a control experiment, seven nanotubes were recorded first with increasing and then with decreasing intensity, and six in the reverse order (Fig. 3). The observed null dependence is inconsistent with cumulative heating or photodamage during data acquisition.

We compare our findings to Ref. 1 using the fractional slope $s = (1/D_0)\, dD/dI$, where $D_0$ is the zero-intensity intercept of a linear fit to each dataset. Because Ref. 1 reports its dependence per unit laser power, converting to intensity requires knowing the FCS focal waist. The smallest waist consistent with the parameters reported in Ref. 1, 0.30-0.34 μm, gives the smallest predicted slope, -1.6 to -2.0% of $D_0$ per kW $cm^{-2}$ at our wavelength. Over our intensity range, this smallest prediction amounts to a decrease of 8-10% for the shorter nanotubes and 4-5% for the longer ones. The slope we measure for the shorter nanotubes excludes even this smallest prediction (Fig. 1). Ref. 1’s tracking data, taken at our wavelength, implies even steeper decrease. Extrapolated linearly, those data reach zero near 0.26 kW $cm^{-2}$, which is close to our lowest intensity, where we measure $D \approx 2.5$ $μm^2$ $s^{-1}$.

## Discussion

Although we find no light-induced slowing when we use direct tracking of the same nanotube product as in Ref. 1 which reports an affirmative conclusion, four differences from Ref. 1 limit the comparison. First, our nanotubes appear to be slightly longer. Ref. 1 reports an average length of about 600 nm from atomic force microscopy, but the longer nanotubes in our images are ~2.0 μm as estimated from the ellipse fitting illustrated in the inset of Fig. 2a. For our shorter nanotubes, using the methods of Li and Tang [11] we estimate from their spread of diffusion coefficients the lengths 0.8-1.8 μm. However, length should not be relevant for comparison to Ref. 1. Because both the number of excitons and the frictional drag scale with length, the fractional change in D should be length-independent. If anything, exciton quenching at the nanotube ends lowers the exciton density in shorter nanotubes, so the longer nanotubes should show a larger effect.

Second, our intensities cover only part of the range used in Ref. 1. Allowing for an absorbance ratio of ~1 and a 16% higher photon flux per watt at 561 nm, our highest intensity corresponds to 5.9 kW $cm^{-2}$ at 485 nm. This is ~1/5 of their highest FCS intensity.

Third, our lowest intensity (0.25 kW $cm^{-2}$) exceeds the maximum at which Ref. 1 performed single-particle tracking (~0.15 kW $cm^{-2}$). Consequently, our data cannot exclude that a low-power slowing down saturates below our minimum intensity. However, the FCS data in Ref. 1 show no such saturation.

Fourth, we use only nanotubes stabilized with deoxycholate, a surfactant for which Ref. 1 reported one of the largest slowing effects. We did not test DNA or other kinds of surfactant wrapped nanotubes, for which ref. 1 also reported slowing.

## Methods

**Samples.** We used the same product as ref. 1 (Signis SG65i, CoMoCAT; Sigma-Aldrich 773735; 0.78 nm mean diameter). These (6,5)-enriched SWCNTs were dispersed in 1% (w/v) sodium deoxycholate (Sigma Aldrich, catalog number D6750) by bath sonication for 15 min, then centrifuged at 20,817 × *g* for 30 min; this cycle was repeated three times. A further 1 h of sonication shortened the nanotubes, followed by 1 h of centrifugation at 20,000 × *g*. For the shorter-nanotube experiments, the dispersion was passed twice through a 0.45 µm PTFE filter, which removed long nanotubes only partially. The dispersion was diluted 100-fold in 1% (w/v) deoxycholate, and a 1.8 µL drop was sealed with Valap (Vaseline, lanolin, and paraffin 1:1:0.7 by weight) between a slide and a 22 × 22 mm coverslip, giving a layer ≈ 3.5 µm thick. To image the longer nanotubes, the sample was diluted another threefold in 1% (w/v) deoxycholate. Measurements were made at room temperature, 22 C.

**Imaging.** Nanotubes were excited at 561 nm (Coherent OBIS 561 nm LS, 200 mW) in epi-illumination through a 100×/1.47 oil objective (Leica HC PL APO CORR TIRF). Images were recorded with a qCMOS camera (Hamamatsu ORCA-Quest, ultra-quiet mode, 0.27 $e^-$ rms read noise, 30% quantum efficiency at 900 nm) using 2 × 2 binning, giving 92 nm per pixel. Emission was first filtered with a long-pass dichroic beamsplitter (Di02-R561-25x36, Semrock, IDEX, USA), then with a 605/70 nm bandpass filter (Chroma ET605/70M) for short nanotubes and a 700 long pass filter (Thorlabs FELH0700) for long nanotubes. Shorter nanotubes were recorded at 10 frames $s^{-1}$ with 100 ms exposures, and longer nanotubes at 100.5 frames $s^{-1}$ with 9.9 ms exposures; each recording had 1,000 frames. The depth of focus was ~0.4 µm.

**Excitation intensity.** Intensity was taken as the incident power, estimating 50% transmission to the sample, divided by the area of a disc 50 µm in diameter, which is the full width at half maximum from Gaussian fitting of the laser beam. Our microscope’s linear field of view was this same number, 50 µm. Output powers of 10, 20, 50, 80, 100, 150 and 200 mW thus correspond to 0.25, 0.51, 1.3, 2.0, 2.5, 3.8 and 5.1 kW $cm^{-2}$.

**Tracking.** The mean of all 1,000 frames was subtracted from each frame as background. The bright particles were detected as local maxima of the negative Laplacian-of-Gaussian (LoG) response; within a 30-pixel region around each maximum, the connected segment was identified and its intensity centroid taken as the nanotube position. Positions in successive frames were linked within 25 pixels by Hungarian assignment, minimizing the total distance with one missing frame allowed, and trajectories of at least 25 frames were kept. Trajectories whose MSD over the first three lags had a log–log slope below 1 or more than 1.4 were excluded as mislinked or immobile; the fraction excluded at each intensity was approximately 23%. For longer nanotubes, the orientation was obtained from an ellipse fitted to the LoG response, and each step was decomposed using the orientation in the preceding frame. Their lengths were taken as the major axis of an ellipse fitted to raw images, corrected for blur by subtracting the apparent width of an immobilized nanotube. Only frames in which the entire nanotube was in the focal plane were tracked. Only trajectories of at least 5 frames were analyzed.

**Diffusion coefficients.** For two-dimensional Brownian motion recorded with an exposure equal to the frame time $\Delta t$ and with localization error $\sigma$[8],

$$MSD(t) = 4Dt + 4\sigma^2 - \frac{4}{3}D\Delta t.$$

For each component parallel or perpendicular to the axis, the factors of 4 become 2. D was obtained from linear fits to the first 2 lags. These ranges were chosen by simulating Brownian motion with localization error and motion blur, balancing tracking error at long lags against statistical error. The localization error was $\sigma = 0.12$ µm, measured on nanotubes immobilized on the glass. $D_r$ was obtained from the mean-squared angular displacement (MSAD) as $MSAD = 2D_rt$.

**Dependence on excitation intensity.** For each dataset we report the fractional slope $s = (1/D_0)\, dD/dI$, obtained as the slope of $\ln D$ against intensity $I = P/(\pi w^2)$, where $D_0$ is the zero-intensity intercept. For the shorter nanotubes, trajectories at each intensity were ranked by brightness and the 600 brightest were analyzed. The number 600 was selected for two reasons. First, it is just below the smallest number detected at any intensity. Second, ranking within each intensity and keeping a fixed number removes the additional dim, faster nanotubes detected at higher intensity, because brightness scales with intensity. Standard errors were obtained by ordinary least squares, treating trajectories as independent.

The diffusion coefficients and their dependence on intensity were calculated by averaging all the tracked trajectories, treating them as independent, using linear fitting with ordinary least squares.

**Prediction from ref. 1.** Our comparison uses the FCS data from Table ST9 of Ref. 1 for sodium deoxycholate-dispersed nanotubes, in which the reported diffusion coefficient decreases linearly from 0.96 to 0.57 $\mu m^2\ s^{-1}$ between illumination powers of 10 and 90 µW. Ref. 1 states that linear extrapolation to zero power gives $D_0 = 1.0\ \mu m^2\ s^{-1}$, corresponding to a fractional slope of -0.49% of $D_0$ per µW. To convert laser power P to intensity I depends on knowing the focal waist, w. Ref. 1 converts diffusion times $\tau_D$ to diffusion coefficients through $D = w^2/(4\tau_D D)$. Their tabulated parameter pairs (e.g. $D = 0.96\ kW\ cm^{-2}$ with $\tau_D = 26$ ms) imply w = 0.30-0.34 µm. The stated confocal excitation volume in Ref. 1 implies confocal waist up to 0.62µm. The conversion also incorporates the absorbance ratio between 561 nm and 485 nm, ~1 (Extended Data Fig. 1a of ref. 1), multiplied by the 16% larger photon flux per watt at 561 nm. Assuming the waist 0.30-0.34 µm, D is predicted to decrease by 1.4-1.7% of $D_0$ per $kW\text{-}cm^{-2}$ at 485 nm and by 1.6-2.0% at 561 nm; this is the smallest predicted effect. For a waist of 0.62 µm, the predicted decrease is 5.8% per kW $cm^{-2}$ at 485 nm and 6.7% at 561 nm. Over our intensity range these lower and upper bounds correspond to predicted decreases of 8–10% and 33% of $D_0$, respectively.

**Temperature.** Four type K thermocouples were attached to the surface of the glass slides. Their absolute uncertainty is 1 °C, and the reading fluctuated by 0.2 °C without illumination. After 2 min of illumination at intensities of 2.5 kW $cm^{-2}$ and above, the rise was at most 0.3 °C.

**Acknowledgments.** Supported by grant DE-SC0025024 funded by the U.S. Department of Energy Office of Basic Energy Sciences.

**Data availability.** Raw data are at 10.5281/zenodo.24654164.

# Figure captions

**Figure 1. Diffusion of shorter nanotubes is independent of illumination intensity.** (a) Distributions of D for single trajectories at seven intensities for the brightest 600 trajectories (violins and individual points); filled circles and bars indicate mean ± s.d.. (b) Number of trajectories measured per video recording as a function of intensity. (c) Log-log plot of ensemble-averaged mean-square displacement (MSD) against time lag at 0.25, 2.0 and 5.1 kW $cm^{-2}$ computed over the first 10 frames of each trajectory (⩾ 25 frames). Error bars denote standard deviation. The solid line indicates normal diffusion, a reference slope of 1.

**Figure 2. Translation and rotation of individual longer nanotubes do not depend on intensity.** (a) MSD parallel (circles) and perpendicular (triangles) to the nanotube axis at 2.5 (green), 3.8 (blue) and 5.1 (purple) kW $cm^{-2}$. Inset: unfiltered image (bottom) and negative Laplacian-of-Gaussian (LoG) filtered image (top) of a nanotube, with the parallel (//) and perpendicular (⊥) directions derived from ellipse fitting. Scale bar, 2 μm. (b) Log-log plot of mean-squared angular displacement (MSAD) against time lag, for the same dataset. (c) Histograms compare the parallel ($D_{\parallel}$; left ordinate, green) and perpendicular ($D_{\perp}$; left ordinate, blue) translational diffusion coefficients at three intensities (left axis) and $D_r$ (right axis, grey) at three intensities (mean ± s.d., n=13 nanotubes, each recorded twice at each intensity). The variance in diffusion coefficients is believed to reflect length differences.

**Figure 3. Nanotube diffusion does not depend on the order of intensities.** Each of the 13 longer nanotubes was recorded twice at 1.3, 2.5 and 3.8 kW $cm^{-2}$. **(a)** Parallel ($D_{//}$, green) and perpendicular ($D_{\perp}$, blue) translational diffusion coefficients, and **(b)** rotational diffusion coefficients ($D_r$), measured at three illumination intensities in different sequence. 7 nanotubes were measured first with ascending intensity (squares), then with descending intensity(diamond). The remaining 6 were measured in the reverse order, descending (triangles) then ascending (circles). Individual points represent single nanotubes (7 and 6 per group); horizontal lines indicate the median, crosses indicate the mean, and diamond bounds represent ± s.d. **(c)** Order of intensities in the two protocols.

**Figure 1**

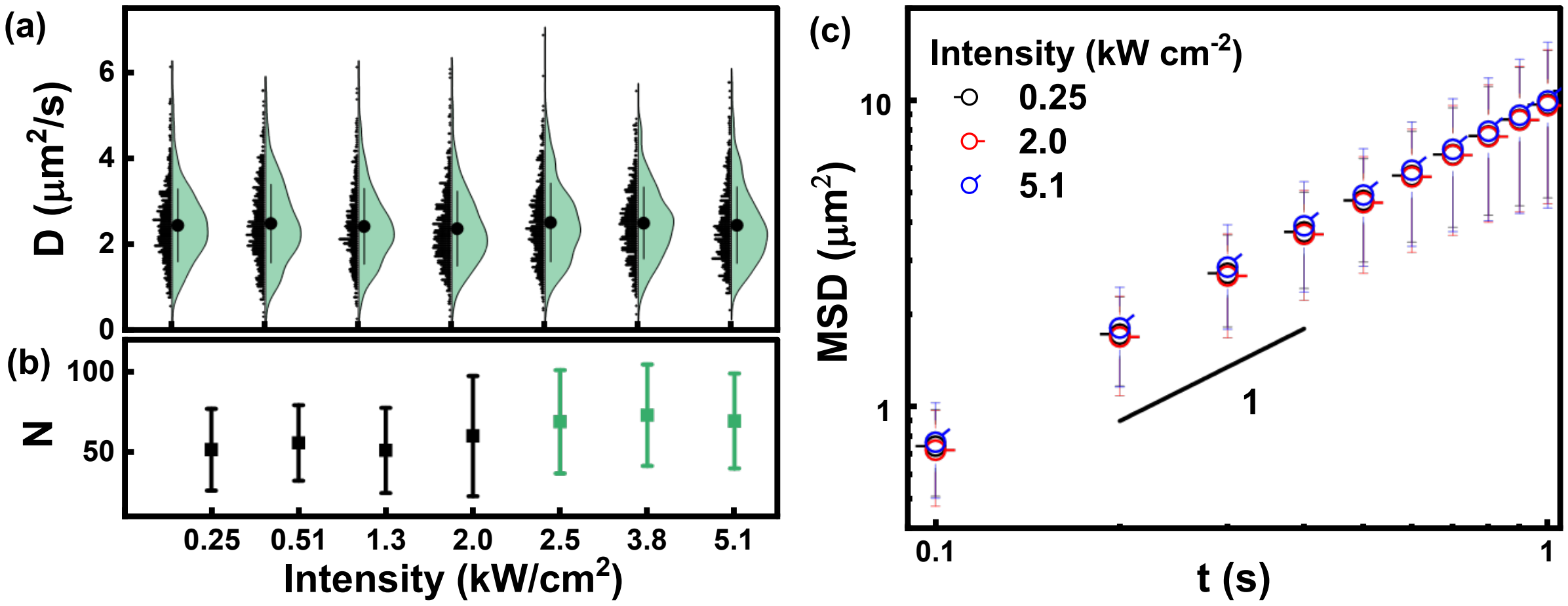

**Figure 2**

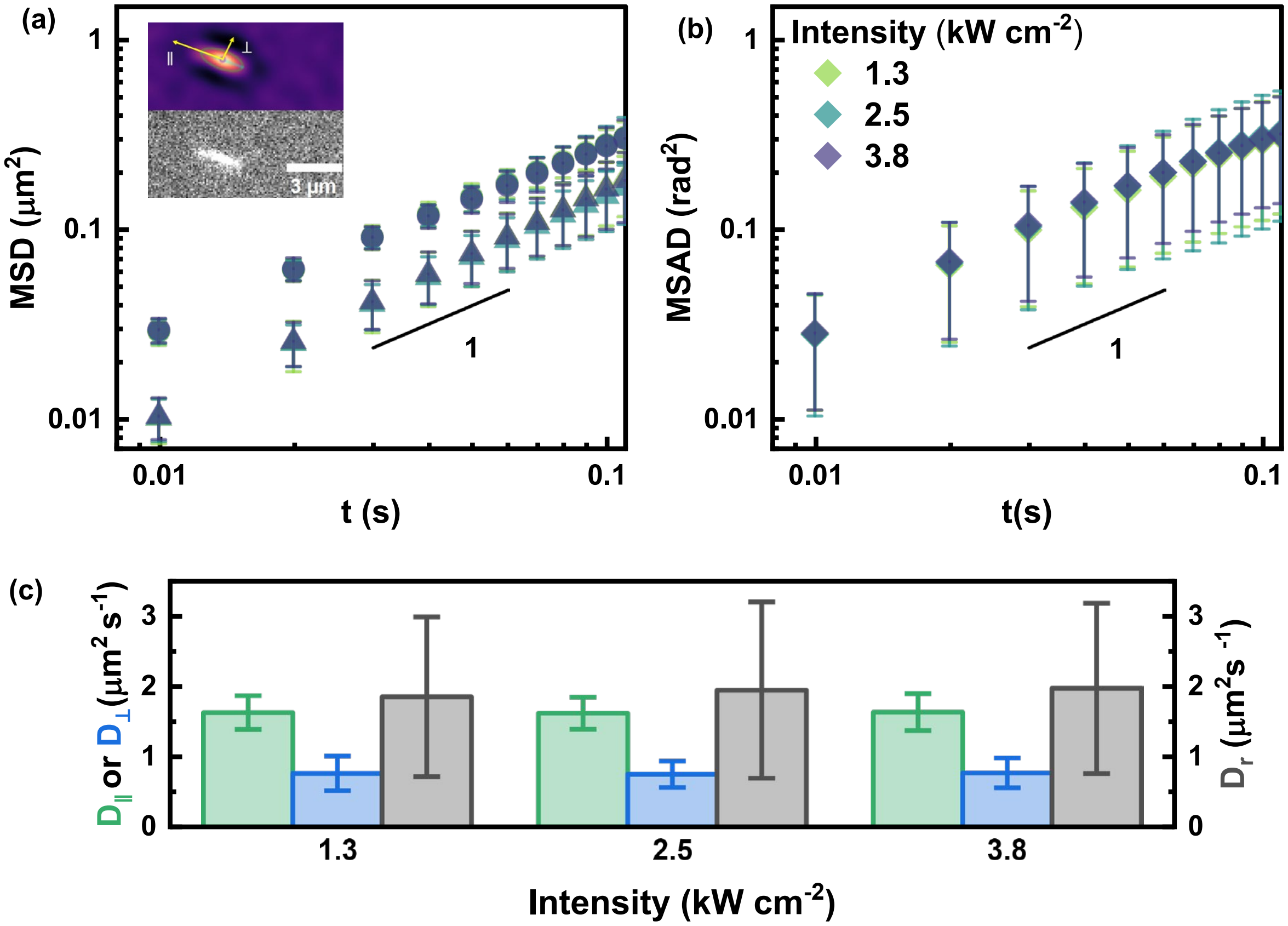

**Figure 3**

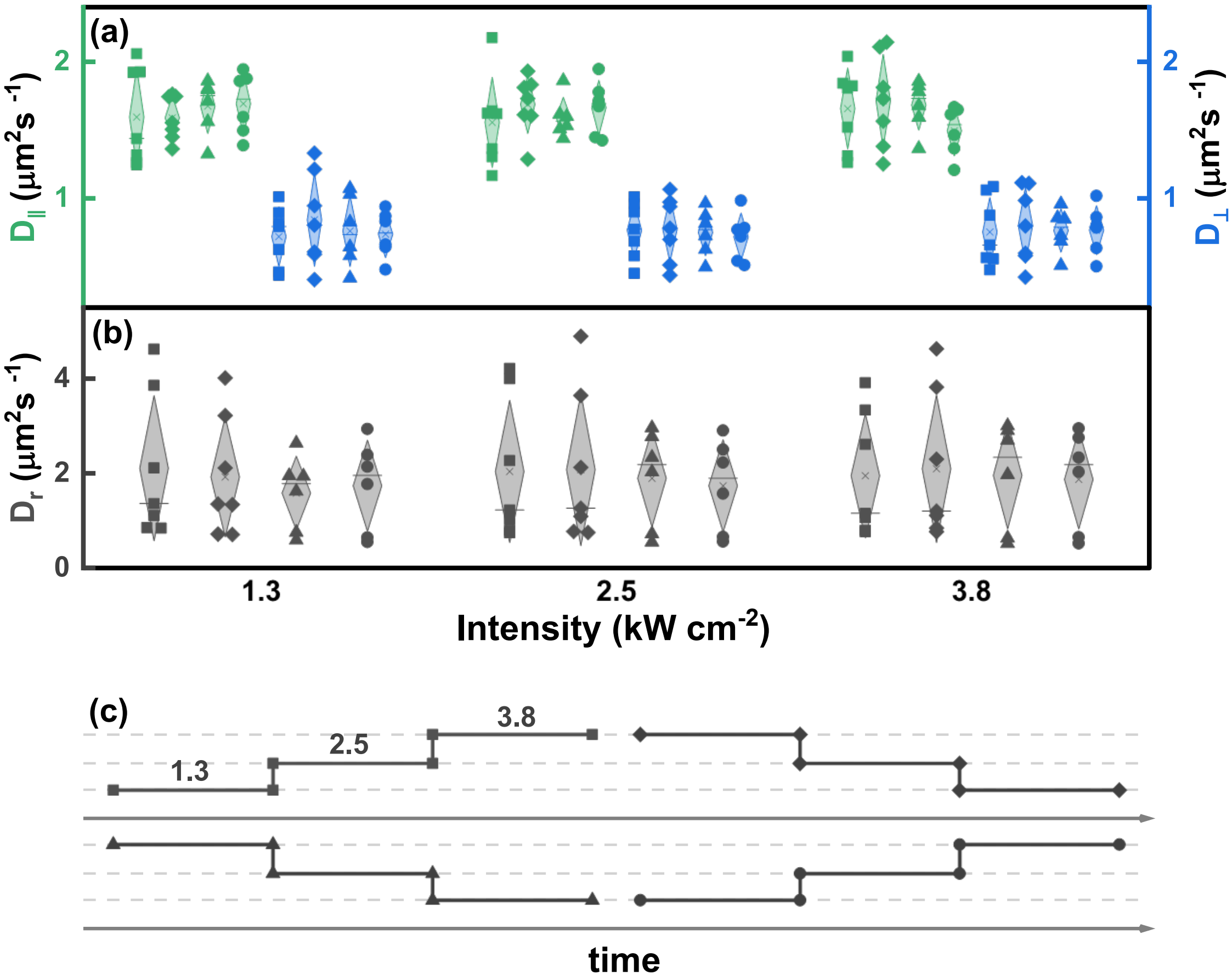

(a)
$D_{\parallel}$ ($\mu m^2 s^{-1}$)
2
1
$D_{\perp}$ ($\mu m^2 s^{-1}$)
2
1
(b)
$D_r$ ($\mu m^2 s^{-1}$)
4
2
0
1.3
2.5
3.8
Intensity ($kW\ cm^{-2}$)
(c)
1.3
2.5
3.8
time